\RequirePackage{silence}
\newif\ifPRLlinenumbers
\PRLlinenumbersfalse
\ifPRLlinenumbers
  \PassOptionsToClass{linenumbers}{revtex4-2}
\fi
\documentclass[aps,prl,reprint,superscriptaddress,floatfix,preprintnumbers]{revtex4-2}
\usepackage[utf8]{inputenc}
\usepackage[T1]{fontenc}
\usepackage{amsmath,amssymb}
\usepackage{graphicx}
\usepackage[dvipsnames]{xcolor}
\usepackage{booktabs}
\usepackage{tikz}
\usetikzlibrary{decorations.pathmorphing}
\definecolor{piblue}{RGB}{33,72,160}
\definecolor{sigred}{RGB}{200,35,35}
\usepackage[colorlinks=true,allcolors=MidnightBlue]{hyperref}
  \usepackage{lineno}
  
  \makeatletter
  \renewcommand{\makeLineNumberRunning}{\ifnum\pagegrid@cur=2\relax\makeLineNumberRight\else\makeLineNumberLeft\fi}
  \makeatother
\ifdefined\pdfsuppresswarningpagegroup\pdfsuppresswarningpagegroup=1\fi
\newcommand{\kT}{k_T}
\newcommand{\gNL}{g_{\rm NL}}
\newcommand{\tauNL}{\tau_{\rm NL}}

\newcommand{\EM}[1]{{\hypersetup{linkcolor=RoyalPurple}\hyperlink{em:#1}{[EM-#1]}}}
\newcommand{\anc}{\cite{Ancillary}}

\makeatletter
\def\@bibdataout@aps{\immediate\write\@bibdataout{@CONTROL{apsrev42Control\longbibliography@sw{,author="48",editor="1",pages="0",title="0",year="1"}{,author="48",editor="1",pages="0",title="",year="1"}}}\if@filesw\immediate\write\@auxout{\string\citation{apsrev42Control}}\fi}
\makeatother

\begin{document}
\raggedbottom

\preprint{SLAC-PUB-261201}
\title{The Trispectrum at the Cosmological Collider: Analytic Shapes and Planck Bounds}

\author{Taushif Ahmed}
\email{taushif.ahmed@ur.de}
\affiliation{Institute for Theoretical Particle Physics, University of Regensburg, 93040 Regensburg, Germany}
\author{Sumit Banik}
\email{banik@stanford.edu}
\affiliation{SLAC National Accelerator Laboratory, Stanford University, Stanford, CA 94309, USA}
\author{Syed Mehedi Hasan}
\email{syed-mehedi.hasan@ur.de}
\affiliation{Institute for Theoretical Particle Physics, University of Regensburg, 93040 Regensburg, Germany}

\begin{abstract}
 The primordial trispectrum probes particle self-interactions during inflation. Using Feynman integration techniques, we compute the contact and exchange trispectra of quasi-single-field inflation, exact in the momenta, at the conformally coupled mass in the weak-mixing limit. We express both as multiple polylogarithms, with uniform transcendental weights set by the number of interactions that break conformal symmetry. Fitting the exact finite-mixing contact template to Planck data, we constrain the quartic self-coupling to $|\lambda|<0.13$ at $95\%$ CL for $m=\rho=H$, about sixteen times tighter than the current bound. We estimate that cubic exchange relaxes this limit to $0.14$. Finally, we derive, for the first time, the ratio of the oscillation amplitude of the collapsed trispectrum to the square of the squeezed bispectrum, in closed form for any mixing.
\end{abstract}

\maketitle

\textit{Introduction}---Inflation provides a unique window into physics at energies near the Hubble scale $H$, which can be as large as $10^{13}\,$GeV~\cite{Planck:2018jri}, well beyond the reach of terrestrial experiments. Heavy particles with masses of order $H$ can be produced during inflation, and they leave distinctive imprints on the primordial correlations~\cite{Chen:2009zp,Baumann:2011nk,Assassi:2012zq,Noumi:2012vr,Arkani-Hamed:2015bza}. This is the program of cosmological collider physics~\cite{Arkani-Hamed:2015bza,Lee:2016vti}, and such signals have been searched for in both the Planck bispectrum~\cite{Planck:2013wtn,Sohn:2024xzd,Suman:2025tpv,Kumar:2026dih,Philcox:2026tjj} and galaxy clustering~\cite{Cabass:2024wob,Green:2023uyz}. 

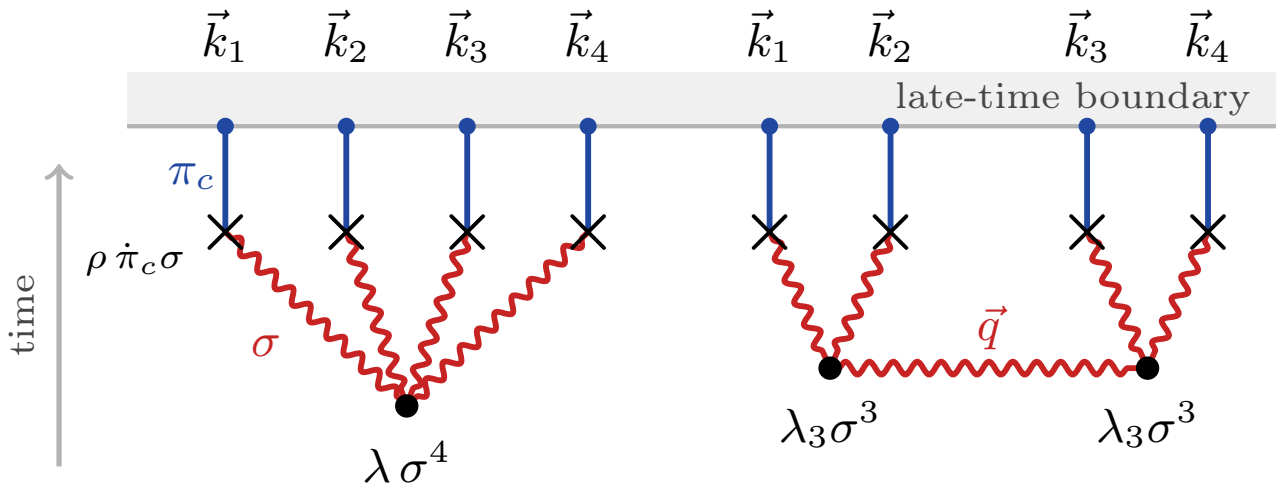
\begin{figure}[t]
\centering
\begin{tikzpicture}[x=1cm,y=1cm,sig/.style={color=sigred,line width=1.1pt,decorate,decoration={snake,amplitude=1.2pt,segment length=4.5pt,pre length=1.5pt,post length=1.5pt}},pil/.style={color=piblue,line width=1.1pt}]
\fill[gray!12] (0.5,0) rectangle (8.1,0.36);
\draw[gray!60,line width=0.8pt] (0.5,0) -- (8.1,0);
\node[anchor=east,gray!55!black,font=\scriptsize] at (8.05,0.18) {late-time boundary};
\draw[->,gray!60,line width=1pt] (0.05,-2.25) -- (0.05,-0.25);
\node[rotate=90,gray!55!black,font=\scriptsize] at (-0.2,-1.25) {time};
\foreach \x/\k in {1.15/1,1.95/2,2.75/3,3.55/4} {\draw[pil] (\x,0) -- (\x,-0.7); \fill[piblue] (\x,0) circle (1.6pt); \node[font=\small] at (\x,0.6) {$\vec k_{\k}$};}
\foreach \x in {1.15,1.95,2.75,3.55} {\draw[sig] (\x,-0.7) -- (2.35,-1.85);}
\foreach \x in {1.15,1.95,2.75,3.55} {\node at (\x,-0.7) {\large$\boldsymbol{\times}$};}
\fill (2.35,-1.85) circle (2.2pt);
\node[font=\small] at (2.35,-2.22) {$\lambda\,\sigma^4$};
\node[piblue,font=\small] at (0.93,-0.33) {$\pi_c$};
\node[sigred,font=\small] at (1.42,-1.45) {$\sigma$};
\node[anchor=east,font=\scriptsize] at (1.0,-0.88) {$\rho\,\dot\pi_c\sigma$};
\foreach \x/\k in {4.75/1,5.55/2,6.85/3,7.65/4} {\draw[pil] (\x,0) -- (\x,-0.7); \fill[piblue] (\x,0) circle (1.6pt); \node[font=\small] at (\x,0.6) {$\vec k_{\k}$};}
\draw[sig] (4.75,-0.7) -- (5.15,-1.6);
\draw[sig] (5.55,-0.7) -- (5.15,-1.6);
\draw[sig] (6.85,-0.7) -- (7.25,-1.6);
\draw[sig] (7.65,-0.7) -- (7.25,-1.6);
\draw[sig] (5.15,-1.6) -- (7.25,-1.6);
\foreach \x in {4.75,5.55,6.85,7.65} {\node at (\x,-0.7) {\large$\boldsymbol{\times}$};}
\fill (5.15,-1.6) circle (2.2pt);
\fill (7.25,-1.6) circle (2.2pt);
\node[font=\small] at (5.15,-1.97) {$\lambda_3\sigma^3$};
\node[font=\small] at (7.25,-1.97) {$\lambda_3\sigma^3$};
\node[sigred,font=\small] at (6.2,-1.33) {$\vec q$};
\end{tikzpicture}
\caption[Tree-level contact and exchange contributions to the trispectrum.]{Tree-level contact and exchange contributions to the trispectrum. Solid blue lines denote the inflaton fluctuation $\pi_c$, wavy red lines denote the massive field $\sigma$, and crosses mark the quadratic mixing insertions. In the left panel, four $\sigma$ lines meet at a quartic vertex. In the right panel, an internal $\sigma$ line joins two cubic vertices in the $12|34$ exchange channel.}
\label{fig:diagrams}
\end{figure}

Like any collider, inflation can probe not only the masses of new particles but also their interactions.
At tree level, the bispectrum is sensitive only to the couplings of such a particle to the inflaton and to its cubic self-interaction. A
quartic self-interaction, in contrast, first contributes to the trispectrum, through a contact diagram in which the four
external lines meet at a single vertex (see Fig.~\ref{fig:diagrams}), so the trispectrum is the leading probe of this coupling. The cubic self-interaction contributes
as well, through the exchange of the particle between two pairs of fluctuations, which produces a characteristic
non-analytic signal in the collapsed limit~\cite{Assassi:2012zq,Arkani-Hamed:2015bza}. A bound on the quartic coupling must account for this exchange. The Planck data constrain the trispectrum through the amplitudes
$\tauNL$ and $\gNL$~\cite{Planck:2019kim,Philcox:2025wts}, and recent analyses also searched for the exchange of light and
heavy particles~\cite{Philcox:2025bvj,Philcox:2025wts}. Since these searches fit templates, the exact shape of the
trispectrum is needed to turn a measured amplitude into a coupling.

Quasi-single-field (QSF) inflation~\cite{Chen:2009we,Chen:2009zp} is the simplest model of cosmological collider physics, in which a scalar of mass $m\sim H$ couples to the inflaton through a quadratic mixing. Its collider signals arise from the exchange of this scalar between inflaton fluctuations, so the inflaton correlators involve massive propagators in de Sitter space. Such correlators are much harder to compute than their flat-space counterparts, and have been studied using the cosmological bootstrap~\cite{Arkani-Hamed:2018kmz,Pimentel:2022fsc}, Mellin space~\cite{Sleight:2019mgd,Sleight:2019hfp,Qin:2022fbv}, Schwinger-Keldysh diagrammatics~\cite{Chen:2017ryl}, and tree-level series and integral representations~\cite{Grafe:2026avi,Grafe:2026dqn}. A weak mixing can be treated perturbatively, as one mixing insertion on each external line at leading order (see Fig.~\ref{fig:diagrams}). Beyond weak mixing, all mixing insertions must be resummed, and the exact mode functions of the coupled system have been found~\cite{An:2017hlx,Iyer:2017qzw,Huenupi:2026abj,Huenupi:2026aqc,Belrhali:2026uxn}.

For the bispectrum, the triple-exchange contribution, in which three massive lines meet at a cubic vertex, was recently obtained in~\cite{Chen:2026khu} as a convergent double series for general mass and mixing, and~\cite{Aoki:2026nqr} derived a double series allowing three distinct exchanged masses. In~\cite{Ahmed:2026qtc}, we obtained its shape in mass expansions exact in the external momenta and related its squeezed limit to the collapsed trispectrum at weak mixing. The trispectrum, the subject of this work, has been computed with mixed propagators in~\cite{Chen:2018sce}, and~\cite{An:2017rwo} obtained its exchange part analytically for small mass and mixing. To our knowledge, closed-form exact expressions in the external momenta have been missing for the contact and exchange amplitudes, even at the conformally coupled mass and leading order in mixing. On the observational side, Planck limits on the local trispectrum have constrained the quartic self-interaction of a light QSF scalar~\cite{McAneny:2017bbv} and of a light spectator field~\cite{Philcox:2025wts}, but not that of a field with a mass of order the Hubble scale.

In this Letter, using Feynman integration techniques, we obtain closed forms for the contact and exchange amplitudes at the conformally coupled mass, to leading order in mixing and exact in the external momenta. They are multiple polylogarithms of uniform weights four and six, respectively. These weights count the four mixing insertions and, for exchange, the two additional cubic vertices that break conformal symmetry. At finite mixing, we fit the contact shape to the Planck temperature and polarization data~\cite{Philcox:2025bvj,Philcox:2025lrr}. The quartic-coupling bound improves on perturbative unitarity at eight of the eleven points tested, by a factor of about sixteen at $m=\rho=H$, where $|\lambda|<0.13$. We estimate that cubic exchange, as allowed by the Planck bispectrum, shifts each bound by less than $5\%$. In the oscillatory regime, we derive the ratio of the oscillation amplitude of the collapsed trispectrum to the square of the squeezed bispectrum in closed form for any mixing. Together with the oscillation frequency, this ratio could determine $m/H$ and $|\rho|/H$ separately.

\textit{Trispectrum from contact and exchange}---In QSF inflation~\cite{Chen:2009we,Chen:2009zp}, the Goldstone boson of
broken time translations $\pi_c$~\cite{Cheung:2007st} couples to a massive scalar $\sigma$ through
\begin{equation}
\frac{\mathcal{L}}{a^3}\supset\rho\,\dot\pi_c\,\sigma-\lambda_3\,\sigma^3-\lambda\,\sigma^4\,,
\label{eq:L}
\end{equation}
where $\rho$ is the quadratic mixing, $\lambda_3$ and $\lambda$ are the cubic and quartic couplings of $\sigma$, and $a$ denotes the scale factor. Both fields have unit sound speed in the absence of mixing. The mass $m$ of $\sigma$ enters through the parameter $\nu=\sqrt{9/4-m^2/H^2}$, which is real for light fields and equal to $i\mu$, with
$\mu=\sqrt{m^2/H^2-9/4}$, for heavy fields.
We define the trispectrum $T$ through the connected equal-time four-point
correlation function at late times,
\begin{equation}
\left\langle\prod_{i=1}^{4}\pi_c(\vec k_i)\right\rangle_c
=(2\pi)^3\delta^{(3)}\!\left(\sum_{i=1}^{4}\vec k_i\right)
T(\vec k_1,\vec k_2,\vec k_3,\vec k_4).
\label{eq:trispectrum-definition}
\end{equation}
The subscript $c$ denotes subtraction of the three products of two-point
functions, and all external momenta are taken incoming.

To leading order in the mixing, $\mathcal{O}(\rho^4)$, the trispectrum is the sum of the contact and
exchange diagrams of Fig.~\ref{fig:diagrams}. In units where $H=1$ and the power spectrum of $\pi_c$ is $P(k)=1/(2k^3)$, it is given by
\begin{equation}
T=\frac{\rho^4}{k_{1234}}\left[-\frac32\lambda A_c+\frac94\lambda_3^2 A_x\right],
\label{eq:T}
\end{equation}
with $k_i=|\vec k_i|$ and $k_{1234}\equiv k_1k_2k_3k_4$. The contact amplitude $A_c$ depends on the four
magnitudes $k_i$ and $\nu$. The exchange amplitude
$A_x=A_s+A_t+A_u$ sums the three pairings $12|34$, $13|24$, and $14|23$.
Each channel also depends on the momentum carried by the exchanged scalar,
for example $q_s=|\vec k_1+\vec k_2|$ for the $s$ channel.
We remove the overall momentum scaling by defining the shape~\cite{Regan:2010cn}
\begin{equation}
S \equiv k_{1234}^{9/4}T.
\label{eq:shape-definition}
\end{equation}
Under a common rescaling $k_i\to\alpha k_i$, $k_{1234}\to\alpha^4k_{1234}$ and $A_{c,x}\to\alpha^{-5}A_{c,x}$, so $T\to\alpha^{-9}T$ and $S$ depends only on momentum ratios.

\textit{The contact and exchange integrals}---Each external $\pi_c$ fluctuation interacts with the $\sigma$ field
through the mixing term in Eq.~\eqref{eq:L}. Integrating over the time of this
mixing in the in-in formalism~\cite{Weinberg:2005vy} gives the mixed propagator
$f_\nu(k,t)$ for each leg~\cite{Chen:2017ryl,Chen:2018sce}
(Eq.~\eqref{eq:mixed-leg} in~\EM{A}). In Euclidean time
$t>0$~\cite{Chen:2017ryl,DiPietro:2021sjt}, the contact contribution is the
product of four such legs, integrated over their common quartic-vertex time,
\begin{equation}
A_c=2\,{\rm Re}\int_0^\infty dt\,t^2\prod_{l=1}^4 f_\nu(k_l,t)\,,
\label{eq:contact}
\end{equation}
which is analytically continued in $\nu$ for light fields.

For an exchange channel, two external legs meet at each cubic vertex,
with the vertices joined by a $\sigma$ propagator. The exchange contribution
combines a time-ordered double integral with products of single-time integrals
from cuts of the internal line. For the $s$ channel, with pairing $12|34$ and
$q=q_s=q_{12}$, this gives
\begin{align}
A_s={}&-2\,{\rm Re}\,X_{12|34}
-\frac2\pi\,{\rm Re}\big[zY_{12}(q_s)Y_{34}(q_s)\big]\nonumber\\
&+\frac2\pi\,{\rm Re}\big[Y_{12}(q_s)\overline{Y_{34}(q_s)}\big]\,.
\label{eq:exchange}
\end{align}
Here $X_{ij|lm}\equiv X(k_i,k_j;k_l,k_m;q_{ij})$ is the time-ordered
double integral, $Y_{ij}(q)\equiv Y(k_i,k_j;q)$ is a single-vertex cut integral,
and $q_{ij}=|\vec k_i+\vec k_j|$. The factor $z=-ie^{i\pi\nu}$ depends only on
the mass. Explicit integrals and the heavy-field continuation are given in~\EM{A}.
The pairings $13|24$ and $14|23$, with $q_t=q_{13}$ and $q_u=q_{14}$,
give $A_t$ and $A_u$, respectively.

These integral representations hold at general mass to leading order in mixing.
We evaluate them analytically at the conformally coupled mass $ m^2 = 2H^2$.
We use the two analytic routes of~\cite{Ahmed:2026qtc}. In the first,
we express the integrals in Mellin-Barnes representation~\cite{Smirnov:2009up,Dubovyk:2022obc}
and evaluate them with \texttt{MBAnalytica}~\cite{MBAnalytica:2026}, using methods
developed in~\cite{Ahmed:2024pxr,Ahmed:2024owh,Ahmed:2025yrx,Ananthanarayan:2020fhl,Banik:2022bmk,Banik:2023rrz,Banik:2025kwa}.
In the second, the conformally coupled propagator reduces to a rescaled flat-space
propagator. We then integrate the vertex times at shifted energies as in the flat-space
wavefunction~\cite{Arkani-Hamed:2017fdk}, and perform the remaining energy
integrals by direct symbolic integration.
Both $A_c$ and $A_x$ are obtained
in terms of multiple polylogarithms~\cite{Goncharov:1998kja}, which can be evaluated numerically with
\texttt{GiNaC}~\cite{Bauer:2000cp,Vollinga:2004sn}.
Their analytic expressions are provided as ancillary files~\anc.

\begin{figure*}[t]
\includegraphics[width=\textwidth]{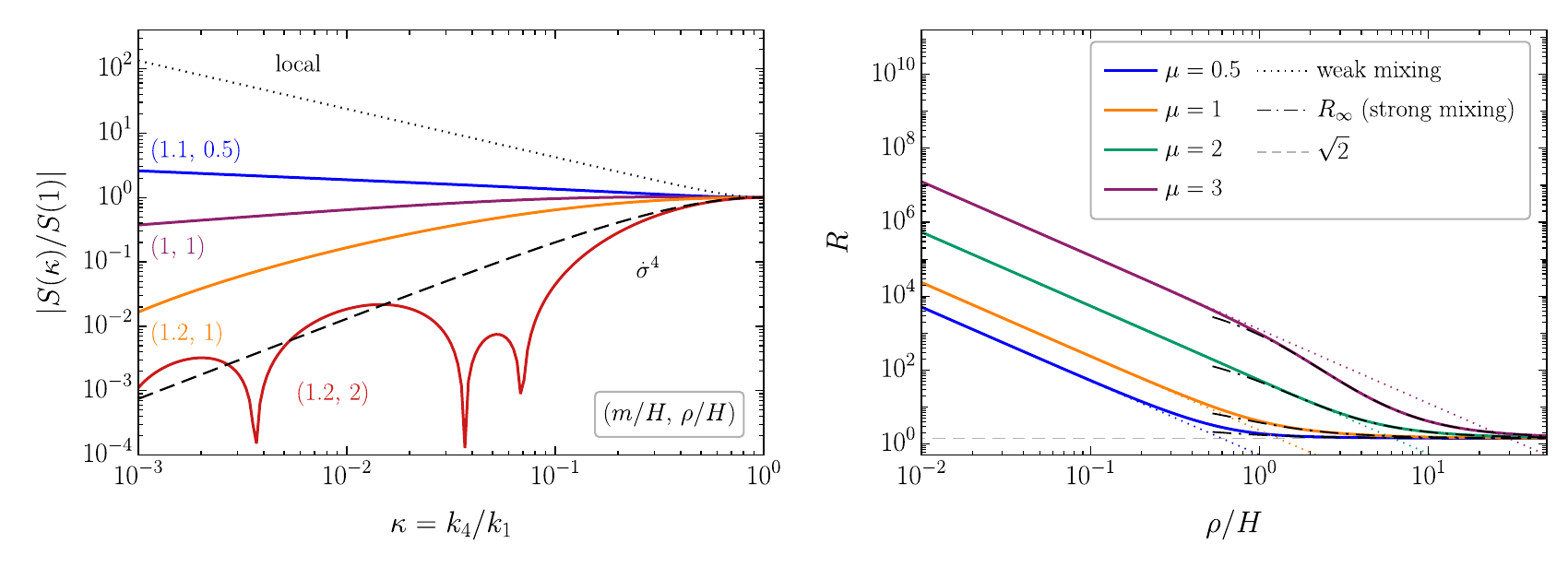}
\caption[Contact shapes and the oscillation-amplitude ratio.]{The left panel shows the normalized contact shape $|S(\kappa)/S(1)|$ for four choices of mass and mixing, with $k_1=k_2=k_3=1$ and $k_4=\kappa$. Here $S$ is the shape defined in Eq.~\eqref{eq:shape-definition} with only the contact contribution retained. The dotted and dashed curves show the local and $\dot\sigma^4$ templates, respectively. Dips mark sign changes. The right panel shows the oscillation-amplitude ratio $R$ of Eq.~\eqref{eq:Rexact} as a function of $\rho/H$ for four masses labelled by $\mu$. The dotted curves show the weak-mixing limit. The dash-dotted curves show the strong-mixing approximation $R_\infty=\sqrt{1+e^{2\pi\epsilon}}$, with $\epsilon=\mu_{\rm eff}-\rho/H$ evaluated along each mass curve. The dashed line marks the fixed-mass limit $R\to\sqrt{2}$ as $\rho/H\to\infty$.}
\label{fig:mixing}
\end{figure*}

\textit{Analytic structure}---At the conformally coupled mass and leading order in mixing, the contact
amplitude $A_c$ and each exchange channel have uniform transcendental weights
four and six, respectively~\cite{Henn:2013pwa,Arkani-Hamed:2023kig}.
In this calculation, each mixing
insertion and cubic vertex contributes a logarithmic measure $dt/t$ and one
unit of weight, whereas the quartic vertex contributes $dt$ and none.
At these orders, the weight thus counts the interactions that break conformal
symmetry, namely the four mixing insertions for contact and, additionally, the two
cubic vertices for exchange.
This counting predicts weight five for the correction to $A_c$ linear in the
deviation from the conformally coupled mass. The expected increase by one is
consistent with the mass-expansion pattern found in other calculations, for
the single-exchange wavefunction~\cite{Baumann:2026atn} and, through second order,
the one-loop cosmological triangle~\cite{Ahmed:2026xek,Ahmed:2026eve}.

For the contact contribution, we also expand in mixing along
$m^2+\rho^2=2H^2$, using the exact propagator of
Eq.~\eqref{eq:conformal} in~\EM{B}. Its mixing-dependent powers have exponents
$\pm i\rho/2$, analogous to the mass-dependent powers in expansions around
conformal coupling~\cite{Baumann:2026atn,Arkani-Hamed:2023kig}.
We obtain uniform weight six at order $\rho^6$.
At order $\rho^8$, all seventeen integrals yield only weight-eight terms, and we checked the full coefficient numerically at two momentum configurations.
These results lead us to conjecture that, in perturbation theory around conformal
coupling, each insertion or vertex that breaks conformal symmetry contributes
one unit of transcendental weight.

Near the massless limit, $m^2/H^2\to0$, both contact and exchange contributions
approach the standard trispectrum forms parametrized by $\gNL$ and $\tauNL$.
At leading order in mixing, we also obtain subleading terms in the Laurent
expansion of the contact amplitude, with coefficients of mixed weight~\EM{A}.

The closed forms also expose momentum singularities. At the conformally coupled
mass and leading order in mixing, analytic continuation to
$\kT=\sum_i k_i\to0$ gives
$A_c\to\log^4\kT/(8k_{1234}\kT)$.
This reproduces the quartic flat-space amplitude~\cite{Maldacena:2011nz,Raju:2012zr,Arkani-Hamed:2017fdk,Arkani-Hamed:2018kmz}
dressed by one logarithm per mixing insertion, connecting to the unitarity bound
on $\lambda$ used below. Folded singularities are absent, as expected for the
Bunch-Davies vacuum~\cite{Holman:2007na,Arkani-Hamed:2018kmz}.

\textit{Checks}---We have checked these results in four ways. First, two independent weak-mixing calculations agree for light
and heavy fields and give the same near-massless and $\rho^6$
coefficients and the same heavy-mass corrections. Second, direct numerical integration checks
the closed forms for both contact and exchange. Third, near the massless
limit, for $(\frac32-\nu)N\gg1$ with $N$ e-folds after horizon exit, we recover
the separate-universe $\tauNL$ and $\gNL$ results~\cite{Wands:2000dp,Byrnes:2006vq},
and for $m\gg H$ both contributions reproduce the trispectrum from the effective
quartic operators~\EM{A}. Fourth, to validate the coupled modes at strong mixing, we
reproduce the power spectrum of~\cite{Huenupi:2026abj,Huenupi:2026aqc}
and compare the bispectrum with \texttt{CosmoFlow}~\cite{Werth:2023pfl,Werth:2024aui}, finding agreement up to $\rho=8H$.

\textit{Planck bounds}---We fit the quartic contact trispectrum to the Planck PR3 temperature and
polarization maps~\cite{Planck:2018yye}, using a template that retains mixing
to all orders~\EM{B}. At $m=\rho=H$ we use the exact mixed propagator on $m^2+\rho^2=2H^2$
(Eq.~\eqref{eq:conformal} in~\EM{B}). This direct fit gives our strongest
pointwise bound, $|\lambda|<0.13$ at $95\%$ CL, about sixteen times
tighter than the perturbative unitarity bound $|\lambda|\le2\pi/3$, obtained
from $|{\rm Re}\,(a_0)|\le1/2$ with $a_0=-24\lambda/(32\pi)$ for identical
particles~\cite{Lee:1977eg}.

In the estimator of~\cite{Philcox:2025bvj,Philcox:2025lrr}, we replace the four
exponential legs of the $\dot\sigma^4$ template~\cite{Smith:2015uia}
with legs computed from the exact mixed propagator. This accounts for
the mass and mixing dependence of the shape, illustrated in
Fig.~\ref{fig:mixing}. After calibration on the same simulations, the
standard $\dot\sigma^4$ template gives coupling errors up to $32\%$ larger
at the points tested~\EM{B}.

\begin{figure*}[t]
\includegraphics[width=0.97\textwidth]{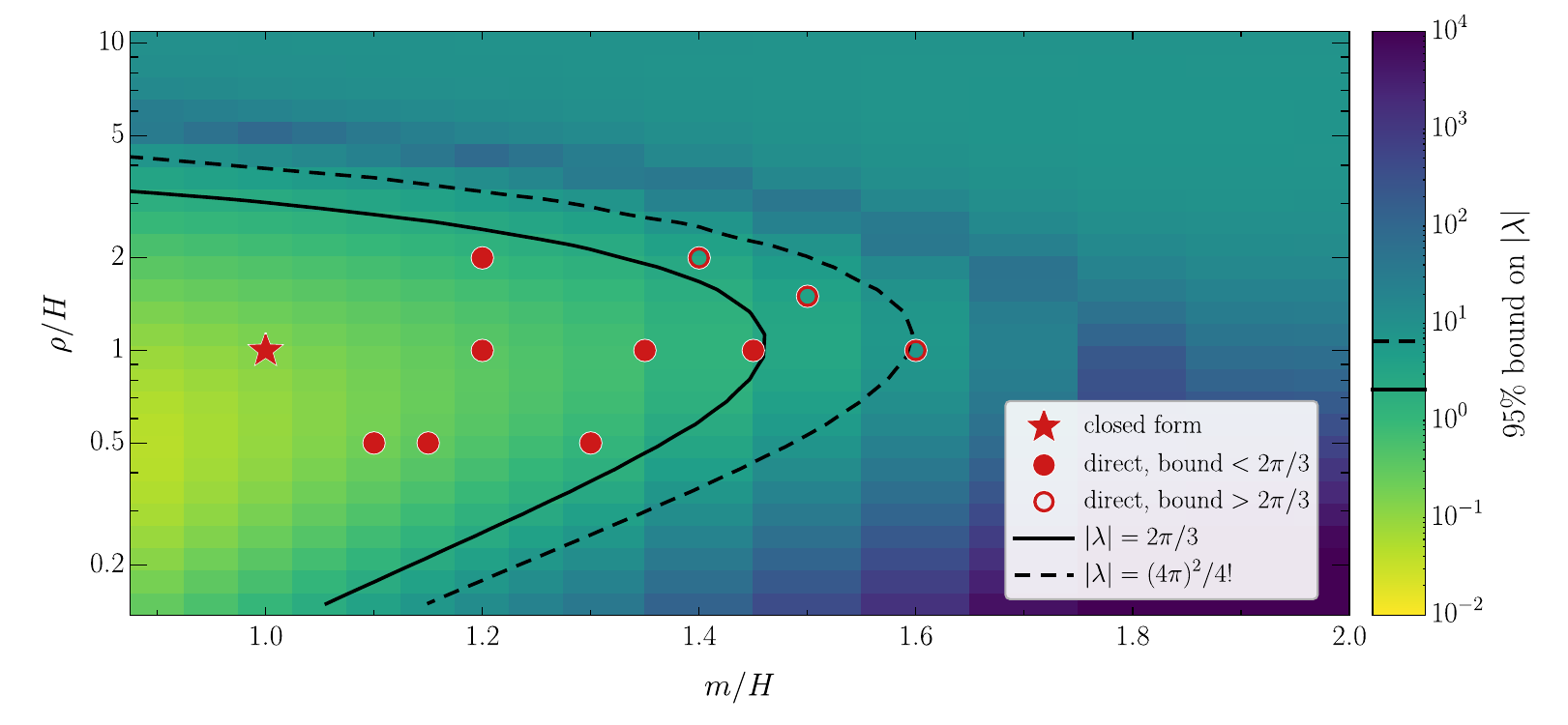}
\caption[Planck bounds on the quartic self-coupling.]{The estimated pointwise 95\% Planck upper bound on the quartic self-coupling $|\lambda|$ is shown in color as a function of mass and mixing. The plot projects the contact shape onto the local and $\dot\sigma^4$ templates and is calibrated against the eleven direct fits in Table~\ref{tab:lambda}. Symbols mark those fits. Filled symbols indicate bounds tighter than the perturbative unitarity bound $2\pi/3$, and the star marks $m=\rho=H$, where the mixed propagator is known in closed form. The solid contour marks an estimated bound of $2\pi/3$, and the dashed contour marks the naive dimensional analysis estimate $(4\pi)^2/4!$~\cite{Manohar:1983md}. Above $\rho=2H$, the plot extrapolates beyond the direct fits. Below $m=0.9H$, the analytic continuation is unstable at small mixing.}
\label{fig:map}
\end{figure*}

Table~\ref{tab:lambda} reports direct fits at eleven $(m,\rho)$ points,
eight of which give pointwise bounds tighter than unitarity~\anc.
The plot in Fig.~\ref{fig:map} estimates bounds across the mass and mixing plane
by projecting onto the local and $\dot\sigma^4$ templates and calibrating
to the direct fits. The projected region below the unitarity bound
reaches masses around $1.4H$ and extends to $\rho\simeq3H$ at $m=0.9H$
by extrapolation beyond the direct fits at $\rho\le2H$.

From the overlap of the primordial shapes, we estimate that a cubic coupling at the
Planck bispectrum limit shifts each pointwise bound by less than $5\%$.
At $m=\rho=H$, the estimated increase is $2.4\%$, from $0.1343$ to $0.1375$ (about $0.14$). Accounting for all eleven
templates together gives a simultaneous bound of $|\lambda|<0.17$ at
that point and leaves seven of the eleven bounds tighter than unitarity~\EM{B}.

\begin{table}[tb]
\caption{Pointwise Planck upper bounds (95\% CL) on the magnitude $|\lambda|$ of the quartic self-coupling from the exact
contact templates, with the PR3
temperature and polarization maps, together with the estimates $\hat\lambda$ and their $1\sigma$ errors. Bold entries are
tighter than the perturbative unitarity bound $2\pi/3$, and the dagger marks the template built from the closed form on
the line $m^2+\rho^2=2H^2$.}
\label{tab:lambda}
\begin{ruledtabular}
\begin{tabular}{cccc}
$m/H$ & $\rho/H$ & $\hat\lambda$ & bound \\
\hline
1.00$^\dagger$ & 1 & $0.058\pm0.038$ & \textbf{0.13}\\
1.10 & 0.5 & $0.083\pm0.061$ & \textbf{0.20}\\
1.15 & 0.5 & $0.13\pm0.09$ & \textbf{0.31}\\
1.20 & 1 & $0.15\pm0.11$ & \textbf{0.36}\\
1.20 & 2 & $0.34\pm0.34$ & \textbf{1.02}\\
1.30 & 0.5 & $0.47\pm0.32$ & \textbf{1.10}\\
1.35 & 1 & $0.36\pm0.27$ & \textbf{0.89}\\
1.40 & 2 & $0.65\pm0.91$ & 2.48\\
1.45 & 1 & $0.66\pm0.54$ & \textbf{1.74}\\
1.50 & 1.5 & $0.88\pm1.02$ & 2.92\\
1.60 & 1 & $2.0\pm2.1$ & 6.1\\
\end{tabular}
\end{ruledtabular}
\end{table}

\textit{Collider signals}---In the collapsed limit, where the momentum $q$ of the exchanged particle becomes small, the
leading non-analytic part of the exchange diagrams factorizes into two bispectra joined by the propagator of $\sigma$~\cite{Assassi:2012zq,Arkani-Hamed:2015bza}.
Using the cutting rule in~\EM{A}, we show that this factorization holds at every mass, so that this
term is fixed by the squeezed bispectrum of the triple exchange~\cite{Chen:2026khu,Ahmed:2026qtc,Aoki:2026nqr},
including its phase. This generalizes the light-field result at weak mixing of~\cite{Ahmed:2026qtc} and makes the
approximate relation between the clock signals~\cite{Chen:2015lza} of the two correlators~\cite{Chen:2018sce} exact. In the oscillatory regime, $m^2+\rho^2>9H^2/4$,
the squeezed bispectrum and the collapsed
trispectrum oscillate as $(k_3/k_1)^{\mp i\mu_{\rm eff}}$ and, for equal hard momenta $k$, $(q/k)^{\mp2i\mu_{\rm eff}}$, with
$\mu_{\rm eff}=H^{-1}\sqrt{m^2+\rho^2-9H^2/4}$~\cite{An:2017hlx,Huenupi:2026aqc}. The complex coefficients $B$ and $C$ of the branches with the upper signs, taken in
the bispectrum of $\pi_c$ in units of $k_1^{-6}(k_3/k_1)^{-3/2}$ and in $T$ in units of $k^{-9}$, combine into
\begin{equation}
R=\frac{|C|\,P_\pi}{|B|^2}\,.
\label{eq:ratio}
\end{equation}
Here $P_\pi$ is the
power spectrum of $\pi_c$ in units of $k^{-3}$. Each branch and its conjugate give a real oscillation of amplitude $2|B|$ or $2|C|$, and
Eq.~\eqref{eq:ratio} built from these real amplitudes gives $R/2$. For tree-level exchange with matched hard momenta, the same vertex integral enters $B$ once and $C$ twice, so it cancels in $R$. With the exact modes we find, for any nonzero mixing in the oscillatory regime~\EM{A},
\begin{equation}
R=\frac{\sqrt{\cosh[\pi(\mu_{\rm eff}+\rho/H)]\,\cosh[\pi(\mu_{\rm eff}-\rho/H)]}}{2\sinh^2(\pi\rho/2H)}\,.
\label{eq:Rexact}
\end{equation}

For a single Gaussian source at tree level, the local exchange amplitude is also fixed by the bispectrum,
$\tauNL=(6f_{\rm NL}^{\rm loc}/5)^2$, while more generally $\tauNL\ge(6f_{\rm NL}^{\rm loc}/5)^2$~\cite{Suyama:2007bg,Smith:2011if,Assassi:2012zq},
and related positivity bounds constrain oscillatory collider signals~\cite{Green:2023ids}.
In contrast, Eq.~\eqref{eq:Rexact} fixes the ratio for these exchange signals. At weak mixing it gives $R=2\cosh(\pi\mu)\,H^2/(\pi\rho)^2$,
and it tends to $\sqrt2$ as $\rho\to\infty$ at fixed $m$ (see Fig.~\ref{fig:mixing}). The oscillation frequency fixes $m^2+\rho^2$, while $R$ decreases strictly with the mixing strength at fixed $\mu_{\rm eff}$, so a joint detection of the two oscillations could determine both the mass and the mixing of the exchanged field.

For light fields at weak mixing, the collapsed trispectrum can constrain the
cubic coupling more tightly than the bispectrum~\cite{Ahmed:2026qtc}. At the
light masses we tested, the Planck exchange templates~\cite{Philcox:2025wts}
are sensitive to values of $\rho^4\lambda_3^2$ well below the perturbative
limits~\cite{Jazayeri:2022kjy,Pinol:2023oux,Philcox:2026rpn}.
For heavy fields, the signal is Boltzmann suppressed, and at weak mixing even in the bispectrum only
the double and triple exchange contributions reach Planck
sensitivity for masses just above $3H/2$~\cite{Philcox:2026rpn}.
At $m=1.58H$ and $\rho=|\lambda_3|=H$, the exact modes give a collapsed
trispectrum oscillation amplitude about twenty times smaller than the Planck
template error. The amplitude is smaller still in the strong-mixing models
we sampled~\EM{A}.

\textit{Conclusions and Outlook}---The trispectrum is the natural probe of the self-interactions of particles present during inflation.
 At the conformally coupled mass ($m^2=2H^2$) and at leading order in mixing, the contact and exchange amplitudes are multiple polylogarithms of uniform weights four and six, respectively. Our expansion around this point supports the conjecture that each insertion or vertex that breaks conformal symmetry contributes one unit of weight. We have also shown that the
contact diagram, a single time integral, serves directly as a template for the Planck trispectrum estimator. With these
templates, the Planck fit at $m=\rho=H$ gives our strongest pointwise bound on the quartic self-coupling, $|\lambda|<0.13$ at $95\%$ CL, about sixteen times tighter than the perturbative unitarity bound. We estimate that a cubic coupling, as allowed by the Planck bispectrum, changes these limits only slightly. For matched hard momenta, tree-level exchange relates the two collider signals through the ratio $R$, which we have derived in closed form for any mixing. The oscillation frequency fixes $m^2+\rho^2$, so a measurement of $R$ could then determine the mixing strength $|\rho|$ and hence the mass $m$. The same integration methods can be applied to compute higher orders in the mixing
and to other cosmological collider models. Mixing between a light and a heavy spectator on the internal exchange line can produce a trispectrum in which a light-field power law modulates a heavy-field oscillation~\cite{Qin:2026tnr}.
Using the exact trispectrum templates, we forecast that cosmic microwave background (CMB) surveys with the noise levels of the Simons Observatory or a CMB-S4-like experiment~\cite{SimonsObservatory:2018koc,CMB-S4:2016ple} could reduce the Planck uncertainty on the quartic coupling by a factor of $1.7$ to $2.7$~\EM{B}. Galaxy surveys may also probe these interactions~\cite{SPHEREx:2014bgr}.

\textit{Acknowledgments}---The work of SMH is supported by the Academic Research Sabbatical Program (ARSP) of the University of Regensburg. SB gratefully acknowledges the financial support of the Swiss National Science Foundation Project No.\ P500-2\_235325 and of the US Department of Energy under contract DE-AC02-76SF00515. The authors used Claude Opus 5.5 and ChatGPT Astra 6.2 to integrate \texttt{MBAnalytica} into their workflow and improve the presentation of the draft manuscript. All AI-assisted outputs were independently reviewed and verified by the authors, who take full responsibility for the manuscript's content.

\bibliography{refs}

\newcommand{\emappendix}[1]{\setcounter{equation}{0}\renewcommand{\theequation}{#1\arabic{equation}}\renewcommand{\theHequation}{EM#1\arabic{equation}}}
\onecolumngrid
\clearpage
\section*{End Matter}
\twocolumngrid

\emappendix{A}
\hypertarget{em:A}{}\textit{A. From the diagrams to the trispectrum}---The trispectrum in Eq.~\eqref{eq:T} combines two ways to correlate four inflaton fluctuations. In the contact diagram, all four couple to the same quartic vertex. In exchange, each pair couples to a cubic vertex and a $\sigma$ propagates between the vertices. Both calculations therefore start with the same external leg, the amplitude $f_\nu(k,t)$ connecting a late-time inflaton fluctuation to a $\sigma$ at Euclidean time $t$.

\textit{Building the integrals:} For an external momentum of magnitude $k=|\vec k|$ and a vertex at Euclidean time $t$, we integrate over the Euclidean time $t'$ at which $\pi_c$ mixes with $\sigma$. This gives the uncut external leg
\begin{equation}
L_\nu(k;t)=\int_0^\infty dt'\,t'^{-1/2}e^{-kt'}K_\nu(kt_>)I_\nu(kt_<),
\end{equation}
where $t_>=\max(t,t')$ and $t_<=\min(t,t')$. The modified Bessel functions $K_\nu$ and $I_\nu$ describe the propagation of $\sigma$ between these times. Their order $\nu=\sqrt{9/4-m^2/H^2}$ is fixed by the mass $m$ of $\sigma$ and the inflationary Hubble rate $H$. Adding the cut contribution~\cite{Tong:2021wai,McCune:2026vqb} gives, with $\varphi=\pi(2\nu+1)/4$,
\begin{equation}
f_\nu(k,t)=L_\nu(k;t)+\Omega_\nu\,\frac{K_\nu(kt)}{\sqrt{2k}}\,,\qquad\Omega_\nu=-\sqrt\pi\,\frac{e^{i\varphi}}{\sin\varphi}\,.
\label{eq:mixed-leg}
\end{equation}
Four such legs leave only the integration over the quartic vertex in Eq.~\eqref{eq:contact}. For exchange, an uncut internal line connects the two vertex times, and cutting it separates their integrals. Specifically, write $f_i(t)=f_\nu(k_i,t)$ and $V_{ij}(t)=t^{1/2}f_i(t)f_j(t)$. For the pairing $ij|lm$ and $q=q_{ij}$, the ingredients of Eq.~\eqref{eq:exchange} are
\begin{align}
Y_{ij}(q)&=\int_0^\infty dt\,V_{ij}(t)K_\nu(qt),\nonumber\\
X_{ij|lm}&=\int_0^\infty dt\,dt'\,V_{ij}(t)V_{lm}(t')K_\nu(qt_>)I_\nu(qt_<).
\end{align}
For heavy fields ($\nu=i\mu$), continue each real combination $2\,{\rm Re}\,F(\nu)$ as $F(\nu)+\overline{F(\bar\nu)}$.

\textit{Where the integrals simplify:} At $m^2=2H^2$, the external leg reduces to $2k\sqrt t\,f=U(kt)-i\pi e^{-kt}$, where
\begin{equation}
U(x)=\int_0^\infty dw\,\frac{2}{w(w+2)}\big(e^{-x}-e^{-(1+w)x}\big)\,.
\label{eq:U}
\end{equation}
Here $x=kt$ and $w$ is a dimensionless integration variable. The factor $t^2$ in Eq.~\eqref{eq:contact} cancels the four factors of $t^{-1/2}$ from the external legs. At fixed auxiliary energies, each remaining term integrates as $\int_0^\infty dt\,e^{-Et}=1/E$, where $E$ is the sum of the four shifted energies. This leaves a rational integrand in the auxiliary variables. For exchange, we combine the regulated cuts before taking $\nu\to1/2$, since poles in individual cuts leave finite terms. The cut internal line gives a product of two single-vertex functions. For the uncut line, the ordered time integrals give the flat-space exchange function at shifted energies. Integrating over the auxiliary energies yields the multiple polylogarithms supplied in~\anc. At $(k_1,k_2,k_3,k_4)=(1,0.9,0.8,0.6)$, for example, $A_c=5.30397017$, and the unrounded result agrees with direct integration to $10^{-29}$. An independent exchange evaluation agrees to $10^{-15}$.

\textit{Moving away from conformal coupling:} Two expansions test different features of the contact result. At leading order in mixing, we can vary the mass. For $\nu=1/2-\delta_m$, differentiating the contact integral at the benchmark above gives $\partial_{\delta_m}A_c|_0=-19.77032$, in agreement with finite differences to $10^{-5}$. Alternatively, we can increase the mixing along $m^2+\rho^2=2H^2$. The next contact term then enters at order $\rho^6$ and has weight six. The former checks the mass dependence of the integral, and the latter tests weight counting when the mixing is expanded by one additional order.

\textit{Light and heavy fields:} Near the massless limit, set $\delta=3/2-\nu$. For $\delta N\gg1$ over the $N$ e-folds after horizon exit, the two contributions reproduce the standard trispectrum amplitudes~\cite{Planck:2019kim}, $\tauNL=\rho^4\lambda_3^2/(4\pi^2\Delta_\zeta^2\delta^6)$ and $\gNL=-(100/81)\rho^4\lambda/(4\pi^2\Delta_\zeta^2\delta^5)+(25/27)\tauNL$, where $\Delta_\zeta^2$ is the amplitude of the curvature power spectrum. For contact we also obtain two subleading terms,
\begin{equation}
\delta^5A_c=\frac29\,\frac{\sum_lk_l^3}{\prod_lk_l^2}+c_1\,\delta+c_2\,\delta^2+O(\delta^3)\,,
\label{eq:light}
\end{equation}
where $c_1$ contains rational terms and logarithms, and $c_2$ contains polylogarithms of weight up to two. At the opposite extreme, $m\gg H$, integrating out $\sigma$ gives effective quartic interactions, with $A_c\sim48/(m^8\kT^5)$ and $A_x\sim144/(m^{10}\kT^5)$. Their first relative corrections are $18H^2/m^2$ and $24H^2/m^2$, respectively.

\textit{The collapsed limit:} As $q\to0$, the non-analytic exchange term separates into two vertex integrals, each fixed by the squeezed bispectrum~\cite{Chen:2026khu,Ahmed:2026qtc}. The exchanged mode then has a much longer wavelength than either of the external pairs. Each pair responds to this long mode through the same vertex that appears in the squeezed three-point function. For a heavy field, the two responses multiply, so the collapsed signal carries twice the logarithmic oscillation frequency of the squeezed signal. The phase is fixed as well. At leading order in mixing, let $\alpha$ multiply $r^{-1/2-i\mu}$ in the squeezed bispectrum, with $r$ the squeezing parameter~\cite{Ahmed:2026qtc}. For hard pairs $(k,k)$ and $(k',k')$, the corresponding branch of $A_s$ is
\begin{equation}
\frac{2\sin^2\varphi}{\pi^2}\,\alpha^2 q^{-2i\mu}(kk')^{i\mu-5/2},
\label{eq:collapsed-phase}
\end{equation}
where $2\sin^2\varphi=1+i\sinh(\pi\mu)$~\cite{Arkani-Hamed:2015bza}.

At finite mixing, write the common hard-mode integral as $S_h$. The oscillatory branch amplitudes are $B=6\lambda_3h_+ S_h$ and $C=36\lambda_3^2N_{-+}S_h^2$, where $h_+$ and $N_{-+}$ are late-time coefficients of the mixed and $\sigma$ propagators. Both the vertex integral and the cubic coupling cancel in $R=|N_{-+}|P_\pi/|h_+|^2$. For the exact modes~\cite{Huenupi:2026aqc,Belrhali:2026uxn}, Gamma-function identities make this ratio elementary, as for the soft-leg moduli of~\cite{Pinol:2026hey}, and give Eq.~\eqref{eq:Rexact}. For the numerical modes, we retain the imaginary part $-\pi\rho/(4H)$ of the early-time rotation angle in the Euclidean initial conditions. Keeping the mixing in those modes matters. At $m=1.58H$ and $\rho=|\lambda_3|=H$, the weak-mixing estimate overpredicts the oscillation amplitude by about a factor of one hundred. The amplitude falls further in the sampled strong-mixing models.

\emappendix{B}
\hypertarget{em:B}{}\textit{B. From the Planck maps to the quartic coupling}---For each chosen mass and mixing, the contact diagram predicts the momentum dependence of the signal. Its overall amplitude is proportional to $\lambda$. We therefore fit one amplitude per template to the Planck temperature and polarization maps.

\textit{Constructing the template:} To include mixing to all orders, we compute the external leg from the coupled modes~\cite{An:2017hlx,Huenupi:2026abj,Huenupi:2026aqc} through
\begin{equation}
\langle\pi_c(\vec k,0)\,\sigma(-\vec k,it)\rangle'=k^{-3}g(kt),
\label{eq:mixed-correlator}
\end{equation}
where the prime removes the momentum delta function. Along $m^2+\rho^2=2H^2$, with $\rho$ in units of $H$, the modes give the closed form
\begin{align}
g(x)={}&-\frac{x^2}2\,\frac{\sinh(\pi\rho/2)}{\pi\rho/2}\nonumber\\
&\times\int_0^\infty dw\,e^{-x(1+w)}\sin\Big[\frac\rho2\Big(\ln\frac{2+w}w-i\pi\Big)\Big]\,,
\label{eq:conformal}
\end{align}
with $x=kt$, which we use for the benchmark $m=\rho=H$. The function $g$ contains the evolution from the quartic vertex to an observed inflaton fluctuation, including repeated mixing along the external leg. The four legs still meet at a single time. This lets us use the \texttt{PolySpec} estimator~\cite{Philcox:2025bvj,Philcox:2025lrr} by replacing the exponential leg of its $\dot\sigma^4$ template with $G(x)=g(x)/x^2$. The fitted contact-template amplitude $g_{\rm NL}^{\rm c}$ determines the curvature trispectrum $T_\zeta$ and the quartic coupling through
\begin{align}
T_\zeta&=\frac{9216}{25}g_{\rm NL}^{\rm c}A^3\,{\rm Re}\int dt\,t^4\prod_l\frac{G(k_lt)}{k_l},\nonumber\\
\lambda&=-\frac{192}{25}A P_\pi^2 g_{\rm NL}^{\rm c},\qquad A=2\pi^2\Delta_\zeta^2.
\end{align}
At each vertex time, the four momentum factors are separable, so the estimator can filter each leg independently before combining them. We express the real part of their product as a sum of products of real legs. For light fields, we integrate the late-time tail analytically, recovering scale invariance to better than $10^{-3}$. After compressing the time grid~\cite{Philcox:2025lrr}, the templates reproduce the full-grid response to within $1\%$. Cancellations in the split limit the direct fits to $\rho\lesssim2H$.

\textit{Direct bounds:} We fit the eleven templates in Table~\ref{tab:lambda} to the PR3 \textsc{smica} maps over $2\le\ell\le2048$~\cite{Planck:2018yye}. We subtract the mean of 100 FFP10 simulations, corrected for their high-$\ell$ noise deficit~\cite{Philcox:2025wts}, and use their scatter times $\sqrt{1+1/100}$ for the uncertainty $\sigma$. The subtraction removes the mean contribution from lensing and from foreground residuals represented in the simulations. As a check on the uncertainty, the simulation scatter and the Monte Carlo Fisher error agree to within $12\%$. Each pointwise upper bound is $|\hat\lambda|+2\sigma$. At $m=\rho=H$ this gives $0.13$. Allowing all eleven fits simultaneously replaces $2$ with $2.90$ and yields $0.17$. The largest excursion among the eleven fits is $1.5\sigma$ (global $p=0.25$). Fitting unresolved point sources jointly lowers the bounds by $3\%$ to $5\%$. The standard $\dot\sigma^4$ template gives errors up to $32\%$ larger than the exact templates. With the latter, the forecast errors at Simons Observatory or CMB-S4-like noise levels are smaller than Planck's by factors of $1.7$ to $2.7$.

\textit{Between the fitted points:} The plot in Fig.~\ref{fig:map} estimates the bound by projecting the contact signal onto the local and $\dot\sigma^4$ templates. We use the PR4~\cite{Planck:2020olo} \textsc{smica} local amplitude~\cite{Philcox:2025wts} and our $\dot\sigma^4$ amplitude, neglecting their small correlation. We multiply the resulting bound by $1.25$, the largest direct-to-projected ratio at the eleven fitted points. Each location thus answers the question of how large $|\lambda|$ could be if the mass and mixing were fixed. The projection becomes unstable when the effective mass parameter $\nu_{\rm eff}=\sqrt{9/4-(m^2+\rho^2)/H^2}$ approaches $5/4$.

\textit{Effect of cubic exchange:} An exchange signal can overlap the contact template and shift its fitted amplitude. We estimate the shift $b\lambda_3^2/H^2$ from the primordial shape overlap, using the Planck equilateral bispectrum~\cite{Planck:2019kim} to bound $|\lambda_3|$. We use exact modes at the seven oscillatory points and the weak-mixing response at the same effective mass at the four lighter points. The estimated shift stays below $0.17\sigma$ and changes the eleven pointwise bounds by less than $5\%$. This estimate omits the response of the filtered sky.

\textit{Light-field templates:} In the primordial space at weak mixing, the light-exchange template~\cite{Philcox:2025bvj} recovers the amplitude of the collapsed trispectrum to within $0.1\%$. The standard $\tauNL$ template recovers about half at $m=0.38H$ and less than $1\%$ at $m=1.02H$.

\end{document}